\documentclass[aps,prl,twocolumn,superscriptaddress,longbibliography,floatfix]{revtex4-2}

\usepackage{graphicx}
\usepackage{amsmath,amssymb}
\usepackage{bm}
\usepackage{hyperref}
\hypersetup{pdftitle={First-Principles Spin Hamiltonians from Maximally Localized Magnon Wannier Functions},
  pdfauthor={Yaroslav Zhumagulov, Emiliano Cruz-Aranda, Denis Kochan, Oleg V. Yazyev},
  pdfkeywords={magnon Wannier functions, maximally localized Wannier functions, spin Hamiltonian, exchange interactions, exchange tensor, linear response, density-functional theory, Dzyaloshinskii-Moriya interaction, Kitaev interaction, topological magnons, altermagnetism, chiral magnons, CrI3, MnTe}}

\graphicspath{{figures/}}

\begin{document}

\title{First-Principles Spin Hamiltonians from Maximally Localized Magnon Wannier Functions}

\author{Yaroslav Zhumagulov}
\email{yaroslav.zhumagulov@epfl.ch}
\affiliation{Institute of Physics, \'Ecole Polytechnique F\'ed\'erale de Lausanne (EPFL), CH-1015 Lausanne, Switzerland}

\author{Emiliano Cruz-Aranda}
\affiliation{Institute of Physics, \'Ecole Polytechnique F\'ed\'erale de Lausanne (EPFL), CH-1015 Lausanne, Switzerland}

\author{Denis Kochan}
\affiliation{Department of Physics and Center for Quantum Frontiers of Research and Technology (QFort), National Cheng Kung University, Tainan 70101, Taiwan}
\affiliation{Institute of Physics, Slovak Academy of Sciences, 84511 Bratislava, Slovakia}

\author{Oleg V. Yazyev}
\affiliation{Institute of Physics, \'Ecole Polytechnique F\'ed\'erale de Lausanne (EPFL), CH-1015 Lausanne, Switzerland}

\date{\today}

\begin{abstract}
First-principles calculations commonly extract magnetic exchange interactions by mapping energy differences between magnetic configurations onto a spin Hamiltonian fixed beforehand, or from infinitesimal rotations of rigid atomic moments.
In our work, we instead derive the spin Hamiltonian from the linear response of a spin--orbit-coupled ground state in density-functional theory.
Since the magnon energies alone do not determine it, we transform the transverse spin fluctuations into maximally localized magnon Wannier functions, which represent the bosons of linear spin-wave theory.
The hopping and pairing amplitudes between the functions reproduce the magnon energies and determine the exchange tensor transverse to the moments.
We demonstrate the method on two systems.
In monolayer CrI$_3$, we identify the Dzyaloshinskii--Moriya coupling as the origin of the topological magnon gap.
In altermagnetic MnTe, we identify the direction-dependent long-range couplings that split the magnons of opposite chirality.
The range and the symmetry of the exchange interactions thus become an outcome of first-principles calculations, without rigid atomic moments.
\end{abstract}

\maketitle

Spin Hamiltonians describe the magnetism of a material in terms of the exchange interactions between its local moments, from which its ordering temperature and its spin-wave spectrum follow~\cite{Szilva_2023}.
The isotropic Heisenberg coupling between near neighbors sets the scale of the excitations, whereas the relativistic terms and the long-range couplings determine their qualitative features.
For instance, the antisymmetric Dzyaloshinskii--Moriya interaction~\cite{Dzyaloshinsky_1958,Moriya_1960} opens topological gaps in the magnon bands of honeycomb ferromagnets~\cite{Owerre_2016,Kim_2016,McClarty_2022}, and couplings that depend on the bond direction split the magnons of altermagnets by chirality~\cite{Smejkal_2023,Liu_2024}.
Since different interactions can produce the same feature of a magnon spectrum~\cite{Chen_2018,Lee_2020,Aguilera_2020,Jaeschke_2021}, first-principles calculations of the exchange interactions complement experiments.

To extract the interactions from first principles, energy mapping compares the total energies of several magnetic configurations~\cite{Xiang_2011,Olsen_2017,Torelli_2020}, and the magnetic force theorem, which in its relativistic form provides the full exchange tensor~\cite{Udvardi_2003,Ebert_2009,He_2021}, evaluates the energy of infinitesimal rotations of the atomic moments~\cite{Liechtenstein_1987,Durhuus_2023}.
Energy mapping fixes the spin model in advance, whereas the force theorem and the inverse susceptibility~\cite{Kotani_2008,Ke_2021} assume rigid atomic moments.
Moreover, the force theorem is exact only in the limits of long wavelengths and strong exchange fields~\cite{Bruno_2003,Katsnelson_2004,Solovyev_2021}.

Alternatively, time-dependent density-functional theory~\cite{Savrasov_1998,Buczek_2011,Rousseau_2012,Cao_2018,Gorni_2018,Skovhus_2021,Skovhus_2022,Skovhus_2022b}, many-body perturbation theory~\cite{Sasioglu_2010,Muller_2016,Olsen_2021,Esquembre_2025}, or constrained density-functional calculations~\cite{Sandratskii_2025} compute magnons without a spin model.
Such calculations yield the magnon energies~\cite{Costa_2020,Olsen_2021,Gorni_2023,Delugas_2023,Esquembre_2025}, including the chiral splitting of altermagnets~\cite{Sandratskii_2025,Zhang_2025,Beida_2025}, and the Chern numbers of the magnon bands~\cite{Liu_2026}.
However, the magnon energies alone do not determine the exchange constants, since a wavevector-dependent transformation of the magnon basis, a change of gauge, modifies the real-space amplitudes of a Hamiltonian but preserves its bands.

For electrons, Wannier functions~\cite{Wannier_1937} of maximal localization~\cite{Marzari_1997,Marzari_2012} fix the gauge and thus transform a band structure into a tight-binding Hamiltonian in real space.
For magnons, Ref.~\cite{Qiu_2025} derived a tight-binding model from Wannier states within an electronic model of twisted bilayer MoTe$_2$.
In our work, we extend the maximal localization of Marzari and Vanderbilt~\cite{Marzari_1997} to magnons, which we obtain from the linear response of a first-principles ground state.
Trial functions choose the bosons of linear spin-wave theory~\cite{Holstein_1940}, one per magnetic atom, and the localization fixes their phases.
The hopping and pairing amplitudes of the resulting bosonic Hamiltonian then determine the exchange constants, without rigid moments or an assumed range or symmetry.

\textit{Exchange interactions from spin waves}---We describe a magnet by a spin model of energy $E=\sum_{i<j}\mathbf S_i\cdot\mathcal J_{ij}\mathbf S_j$, with the spin $\mathbf S_i$ of length $S$ on the magnetic atom $i$ and the $3\times3$ exchange tensor $\mathcal J_{ij}$ of the bond $ij$.
In the ground state, the spin points along $\mathbf e_{3,i}=\mathbf e_{1,i}\times\mathbf e_{2,i}$, with orthogonal unit vectors $\mathbf e_{1,i}$ and $\mathbf e_{2,i}$ perpendicular to it, and has the components $S^\alpha_i=\mathbf e_{\alpha,i}\cdot\mathbf S_i$.
Linear spin-wave theory~\cite{Holstein_1940} expresses small deviations through the bosons $b_i=(S^1_i+iS^2_i)/\sqrt{2S}$, which carry the transverse spin $\sqrt{S/2}\,(\mathbf e_{1,i}-i\mathbf e_{2,i})$ and have the Hamiltonian
\begin{equation}
  \mathcal H=\sum_{ij}A_{ij}\,b^\dagger_ib_j
  +\frac12\sum_{ij}\big(B_{ij}\,b^\dagger_ib^\dagger_j+\mathrm{H.c.}\big)
  \label{eq:boson}
\end{equation}
with the hopping amplitudes $A_{ij}$ and the pairing amplitudes $B_{ij}$, where H.c.\ denotes the Hermitian conjugate and $\hbar=1$.
With the components $\mathcal J^{\alpha\beta}_{ij}=\mathbf e_{\alpha,i}\cdot\mathcal J_{ij}\mathbf e_{\beta,j}$, the amplitudes are, for $i\neq j$~\cite{suppl},
\begin{align}
  A_{ij}&=S\,\big(J_{\perp,ij}-iD_{z,ij}\big),\label{eq:A}\\
  2B_{ij}&=S\big(\mathcal J^{11}_{ij}-\mathcal J^{22}_{ij}\big)
  +iS\big(\mathcal J^{12}_{ij}+\mathcal J^{21}_{ij}\big),\label{eq:B}
\end{align}
with $J_{\perp,ij}=(\mathcal J^{11}_{ij}+\mathcal J^{22}_{ij})/2$ and $D_{z,ij}=(\mathcal J^{12}_{ij}-\mathcal J^{21}_{ij})/2$.
For parallel moments, $J_{\perp,ij}$ is the Heisenberg coupling of the transverse spin components and $D_{z,ij}$ the $\mathbf e_3$ component of the Dzyaloshinskii--Moriya vector $\mathbf D_{ij}$ in the energy $\mathbf D_{ij}\cdot(\mathbf S_i\times\mathbf S_j)$; the pairing amplitudes, which only spin--orbit coupling permits, carry the anisotropic exchange.
Of the elements with the index $3$, only the sum of $\mathcal J^{33}_{ij}$ over the bonds of an atom enters, through the on-site amplitude~\cite{suppl}.
For antiparallel moments with a common $\mathbf e_1$, however, $\mathbf e_2$ and $\mathbf e_3$ reverse sign between the two atoms, so that the hopping and pairing amplitudes interchange their roles: an isotropic coupling $J_{ij}$ implies $\mathcal J^{11}_{ij}=-\mathcal J^{22}_{ij}=J_{ij}$, and thus $A_{ij}=0$ and $B_{ij}=SJ_{ij}$.

The amplitudes contain the exchange tensor transverse to the moments, provided that they refer to the bosons $b_i$ of the spin model.
A first-principles calculation must therefore provide the bosons themselves and not only the magnon energies.

\textit{Magnons from linear response}---A fluctuation of the ground state at the wavevector $\mathbf q$ modulates the charge and magnetization densities by the four components of $\varphi(\mathbf r)\,e^{i(\mathbf q\cdot\mathbf r-\omega t)}$ plus its complex conjugate at the position $\mathbf r$ and the time $t$, with the frequency $\omega$ and the lattice-periodic field $\varphi=(\varphi_0,\varphi_x,\varphi_y,\varphi_z)$.
It modifies the Kohn--Sham potential and magnetic field by $\mathcal K\varphi$, where the kernel $\mathcal K$ is the second derivative of the Hartree and exchange--correlation energy with respect to the four densities, in the adiabatic local-density approximation.
The electrons respond with the field $\chi^0(\mathbf q,\omega)\mathcal K\varphi$, where $\chi^0$ is the Kohn--Sham response function.
A magnon is a self-sustained fluctuation, equal to the response to its own perturbation,
\begin{equation}
  \chi^0(\mathbf q,\omega)\,\mathcal K\,\varphi=\varphi,
  \label{eq:magnon}
\end{equation}
that is, a pole of the spin susceptibility of time-dependent density-functional theory~\cite{Runge_1984,Gross_1985,Savrasov_1998,Liu_2026}.
To first order, the perturbation modifies the occupied orbitals $\psi_{\ell\mathbf k}$, of band $\ell$, wavevector $\mathbf k$, and energy $\varepsilon_{\ell\mathbf k}$, by $\Delta\psi^\pm_{\ell\mathbf k}$ at the wavevectors $\mathbf k\pm\mathbf q$.
The corrections satisfy the Sternheimer equations~\cite{de_Gironcoli_1995,Baroni_2001,Zhumagulov_2026} and determine the response,
\begin{equation}
\begin{gathered}
  \big(H^{\mathrm{KS}}-\varepsilon_{\ell\mathbf k}\mp\omega\big)\,\Delta\psi^\pm_{\ell\mathbf k}=-P\,v^\pm\,\psi_{\ell\mathbf k},\\
  \chi^0\mathcal K\varphi=e^{-i\mathbf q\cdot\mathbf r}\sum_{\ell\mathbf k}\big[\psi^\dagger\hat\sigma\,\Delta\psi^++(\Delta\psi^-)^\dagger\hat\sigma\,\psi\big]_{\ell\mathbf k},
\end{gathered}
  \label{eq:sternheimer}
\end{equation}
where $H^{\mathrm{KS}}$ is the Kohn--Sham Hamiltonian, $P$ projects onto the empty states, $v^+=(v^-)^\dagger=e^{i\mathbf q\cdot\mathbf r}\,\mathcal K\varphi\cdot\hat\sigma$ is the perturbation, and $\hat\sigma=(1,\hat\sigma_x,\hat\sigma_y,\hat\sigma_z)$ denotes the unit and Pauli matrices.

In a magnet with $N$ magnetic atoms per unit cell, each moment fluctuates along the two directions perpendicular to it.
The resulting $2N$ transverse fluctuations are the eigenfields $\varphi_m$ of the response, $\chi^0(\mathbf q,0)\mathcal K\varphi_m=\lambda_m\varphi_m$, with the eigenvalues $\lambda_m$ closest to unity, the value that Eq.~(\ref{eq:magnon}) requires~\cite{Zhumagulov_2026,suppl}.
For magnons far below the electron--hole continuum, we expand $\chi^0$ to first order in $\omega$, which yields the adiabatic spin dynamics of Refs.~\cite{Niu_1998,Gebauer_2000,Lin_2024}.
For a fluctuation $\varphi=\sum_nu_n\varphi_n$ with the coefficients $u_n$, Eq.~(\ref{eq:magnon}) multiplied by $\varphi_m^\dagger\mathcal K$ then reduces to $Cu=\omega Gu$ with the Hermitian matrices
\begin{equation}
  \thickmuskip=4mu
  C_{mn}=-(1-\lambda_n)\varphi_m^\dagger\mathcal K\varphi_n,\;
  G_{mn}=-\varphi_m^\dagger\mathcal K\partial_\omega\chi^0\mathcal K\varphi_n,
\label{eq:pair}
\end{equation}
where products of fields include the integral over the unit cell and $\partial_\omega\chi^0$ at $\omega=0$ follows, like $\chi^0(\mathbf q,0)$, from the solutions of Eq.~(\ref{eq:sternheimer})~\cite{suppl}.
The matrix $C$ is, to leading order in $1-\lambda_n$, the curvature of the energy with respect to the fluctuations, and the metric $G$, the Berry curvature of the ground state~\cite{Niu_1998,Lin_2024,suppl}, defines the norm $u^\dagger Gu$ of a fluctuation.
At every $\mathbf q$, $G$ has $N$ positive and $N$ negative eigenvalues.
For a stable ground state, therefore, $N$ solutions have positive norm, the magnons; the other $N$, their partners, are the conjugates $(-\omega,\varphi^*)$ of the magnons $(\omega,\varphi)$ at $-\mathbf q$.
The only exception is a Goldstone mode of zero frequency, whose norm can vanish.

\textit{Magnon Wannier functions}---With the method of Marzari and Vanderbilt~\cite{Marzari_1997,Marzari_2012}, we localize the eigenfields into magnon Wannier functions,
\begin{equation}
  w_n(\mathbf r;\mathbf q)=\sum_{m=1}^{2N}\varphi_m(\mathbf r;\mathbf q)\,U_{mn}(\mathbf q),\quad U^\dagger GU=\sigma_3,
  \label{eq:U}
\end{equation}
with the diagonal matrix $\sigma_3$ of $N$ entries $+1$, the norm of a boson, and $N$ entries $-1$, the norm of its partner~\cite{Colpa_1978}.
We denote the first $N$ functions by $w_a$ and choose the others as their partners, $w_{N+a}(\mathbf r;\mathbf q)=w_a^*(\mathbf r;-\mathbf q)$.
The partners are essential: Wannier functions of the magnons alone would reproduce the same energies, but without the pairing amplitudes, which contain the exchange between antiparallel moments.

First, we choose by hand the trial functions that define the centers and the polarization of the Wannier functions.
On each magnetic atom $a$, we place an $s$ wave $g_a$ of positive norm with the circular polarization $\mathbf e_{1,a}-i\mathbf e_{2,a}$ of the boson $b_a$, and for its partner the complex conjugate $g_{N+a}=g_a^*$.
The eigenfields determine $\mathbf e_{3,a}$~\cite{suppl}, whereas the angle of $\mathbf e_{1,a}$ about it is free; in a collinear magnet, we choose a common $\mathbf e_1$ for all atoms.
The radial shape of the trial functions hardly affects the couplings~\cite{suppl}.
The projections of the trial functions onto the eigenfields, $Q_{mn}=\varphi_m^\dagger g_n$, normalized as in Eq.~(\ref{eq:U}), yield the initial matrix $U=Q(\sigma_3Q^\dagger GQ)^{-1/2}$.
The trial functions thus select the subspace of positive norm that the $N$ functions $w_a$ span, and fix the mixing of the magnons with their partners.

Second, we minimize the spread of the functions, which follows from the overlaps between neighboring wavevectors.
The metric $G$ is an overlap of electron--hole pairs and not of the fields~\cite{suppl}, so that the pairs assume the role of the Bloch states.
The solutions $\Delta\psi^\pm_{m\ell\mathbf k}$ of Eq.~(\ref{eq:sternheimer}) for $\varphi_m$ at $\omega=0$ form pairs of an electron at $\mathbf r_e$ and a hole at $\mathbf r_h$,
\begin{equation}
  \Psi^\pm_m(\mathbf r_e,\mathbf r_h;\mathbf q)=\frac1{\sqrt{N_k}}\sum_{\ell\mathbf k}\Delta\psi^\pm_{m\ell\mathbf k}(\mathbf r_e)\,\psi^*_{\ell\mathbf k}(\mathbf r_h),
  \label{eq:pairs}
\end{equation}
with $N_k$ wavevectors $\mathbf k$; each position includes a spin index.
We define the position of a pair as its center $(\mathbf r_e+\mathbf r_h)/2$, as for excitons~\cite{Haber_2023}.
The lattice-periodic parts $\Phi_m=e^{-i\mathbf q\cdot(\mathbf r_e+\mathbf r_h)/2}\,(\Psi^+_m,\Psi^{-*}_m)$ of the pairs then have the overlaps
\begin{equation}
  M_{mn}(\mathbf q,\mathbf b)=\Phi_m^\dagger(\mathbf q)\,\sigma_3\,\Phi_n(\mathbf q+\mathbf b)
  \label{eq:overlap}
\end{equation}
between the neighbors $\mathbf q$ and $\mathbf q+\mathbf b$, where $\sigma_3$ acts on the two components of a pair and $M(\mathbf q,0)=G(\mathbf q)$.
We minimize the spread of the pair centers, a function of $U^\dagger(\mathbf q)M(\mathbf q,\mathbf b)U(\mathbf q+\mathbf b)$~\cite{suppl}, over unitary combinations of the $N$ functions $w_a$ within the selected subspace.

The localization thus fixes the remaining gauge freedom, up to a constant phase that rotates $\mathbf e_{1,a}$ and preserves the exchange tensor.
Together, the two steps determine the bosonic Hamiltonian
\begin{equation}
  H(\mathbf q)=U^\dagger(\mathbf q)\,C(\mathbf q)\,U(\mathbf q)=
  \begin{pmatrix}A(\mathbf q)&B(\mathbf q)\\ B^\dagger(\mathbf q)&A^*(-\mathbf q)\end{pmatrix},
  \label{eq:bdg}
\end{equation}
with the $N\times N$ hopping block $A$ and pairing block $B$; the positive eigenvalues of $\sigma_3H(\mathbf q)$ are the magnon energies.
In real space, the magnon Wannier function $i=(a,\mathbf R)$ of the unit cell at the lattice vector $\mathbf R$ is $w_i(\mathbf r)=N_q^{-1}\sum_{\mathbf q}e^{i\mathbf q\cdot(\mathbf r-\mathbf R)}w_a(\mathbf r;\mathbf q)$, with the $N_q$ wavevectors of the mesh.
The Fourier transforms $A_{ij}$ and $B_{ij}$ of the blocks are the amplitudes of Eq.~(\ref{eq:boson}), in which $b^\dagger_i$ and $b_i$ create and annihilate a boson in $w_i$~\cite{suppl}.
The bosons are those of the spin model if $w_i$ carries the integrated spin $\sqrt{S/2}\,(\mathbf e_{1,i}-i\mathbf e_{2,i})$ and no opposite polarization on any magnetic atom, which we verify for each material~\cite{suppl}.

\begin{figure*}[t]
\includegraphics[width=\textwidth]{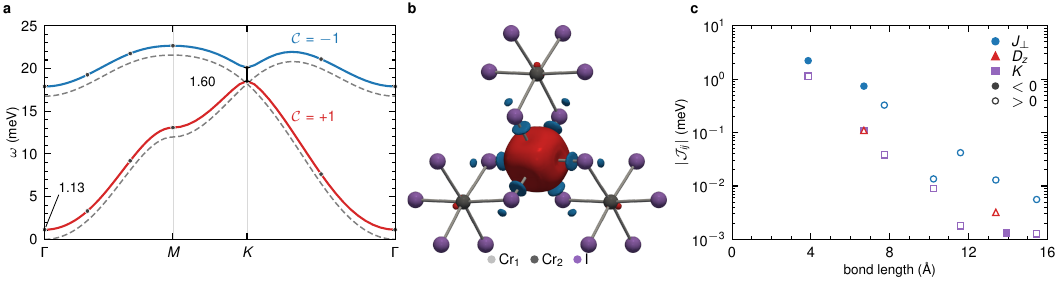}
\caption{\label{fig:model}%
Monolayer CrI$_3$.
(a) Magnon energies of Eq.~(\ref{eq:bdg}) along $\Gamma$--M--K--$\Gamma$ (lines), colored by the Chern number $\mathcal C$ of each band, with the energies of the $6\times6$ mesh (dots) and the gaps at $\Gamma$ and K marked in meV; M is the midpoint of a zone edge.
The dashed lines retain only the terms allowed without spin--orbit coupling.
(b) Real part of the component along $\mathbf e_1-i\mathbf e_2$ of the magnon Wannier function of Cr$_1$, seen along the layer normal: isosurfaces, red where positive and blue where negative.
(c) Magnitudes of the couplings $J_\perp$, $D_z$, and $K$ of each shell of neighbors (Table~S1~\cite{suppl}) against the bond length, filled where negative.}
\end{figure*}

\textit{Monolayer CrI$_3$}---The Cr$^{3+}$ ions form a honeycomb lattice, with $S=3/2$ and moments normal to the layer~\cite{Huang_2017}.
Studies attribute the gap of the Dirac magnons at the zone corner K, observed by neutron scattering on the bulk~\cite{Chen_2018,Chen_2021,Yao_2026}, either to Dzyaloshinskii--Moriya or to Kitaev interactions~\cite{Chen_2018,Lee_2020,Aguilera_2020,Jaeschke_2021,Bandyopadhyay_2022}.
In the local-density approximation with spin--orbit coupling~\cite{suppl}, the ground state is a ferromagnetic insulator with a band gap of $0.86$~eV and a moment of $3.01$~$\mu_{\mathrm B}$ per formula unit~\cite[Fig.~S1]{suppl}.
On a $6\times6$ mesh of $\mathbf q$, the Hamiltonian~(\ref{eq:bdg}) yields two magnon bands [Fig.~\ref{fig:model}(a)]: an acoustic branch starting at the anisotropy gap $\omega_0=1.13$~meV at the zone center $\Gamma$, and an optical branch starting at $17.9$~meV.
At K, a gap of $1.60$~meV separates the two branches, larger than the $0.3$ to $1.5$~meV of earlier calculations with other approximations or lattice constants~\cite{Olsen_2021,Gorni_2023,Delugas_2023,Liu_2026,Esquembre_2025}.

The magnon Wannier functions are centered on the Cr atoms [Fig.~\ref{fig:model}(b)], and their integrated spin corresponds to a length of $1.51$, close to $S=3/2$; the spread of their pair centers is $1.18$~\AA$^2$~\cite{suppl}.
The hopping block is Haldane's model~\cite{Haldane_1988} extended to the third neighbors: the amplitudes are real between first and third neighbors and complex between second neighbors, where the imaginary part changes sign with $\nu_{ij}$, $+1$ ($-1$) if the path from $i$ to $j$ over their common neighbor turns counterclockwise (clockwise) about $\mathbf e_3$.
Alone, the hopping block opens a gap of $1.67$~meV at K, with the Chern numbers $\mathcal C=+1$ and $-1$ of the lower and the upper band~\cite{Fukui_2005,suppl}.
Without spin--orbit coupling, in contrast, the symmetries of a collinear ferromagnet permit only real hopping amplitudes and no gap at $\Gamma$~\cite{suppl}.
If we retain only the permitted terms, the two branches cross at K [Fig.~\ref{fig:model}(a)].

\begin{figure*}[t]
\includegraphics[width=\textwidth]{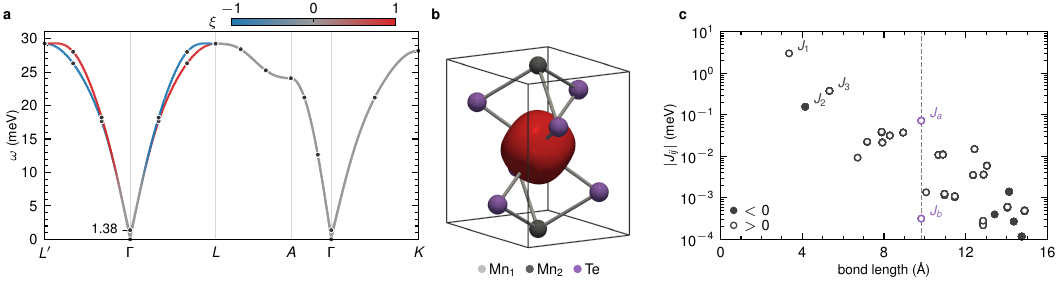}
\caption{\label{fig:mnte}%
Altermagnetic MnTe.
(a) Magnon energies of Eq.~(\ref{eq:bdg}) along L$'$--$\Gamma$--L--A--$\Gamma$--K (lines), colored by the chirality $\xi$, $+1$ ($-1$) for a precession in the sense fixed by the spin of atom Mn$_1$ (Mn$_2$) of the cell, gray where the two magnons are degenerate, with the energies of the $6\times6\times6$ mesh (dots) and the gap at $\Gamma$ marked in meV; A and L lie above $\Gamma$ and M on the zone face, and L$'$ is L turned by $60^\circ$ about the hexagonal axis $c$.
(b) Magnon Wannier function of Mn$_1$ as in Fig.~\ref{fig:model}(b), in the unit cell centered on Mn$_1$, with its six Te neighbors and $c$ up.
(c) Magnitudes of the couplings $J_{ij}$ above $10^{-4}$~meV against the bond length, filled where negative, with $J_a$ and $J_b$ (purple) on the shell of $9.82$~\AA\ (dashed).}
\end{figure*}

Equations~(\ref{eq:A}) and~(\ref{eq:B}) convert the amplitudes into the exchange constants of Fig.~\ref{fig:model}(c)~\cite[Table~S1]{suppl}, which combine into the spin Hamiltonian
\begin{equation}
\begin{aligned}
E={}&\sum_{s=1}^{3}J_{\perp,s}\sum_{\langle ij\rangle_s}\mathbf S_i\cdot\mathbf S_j
+D_z\sum_{\langle ij\rangle_2}\nu_{ij}\,\hat{\mathbf n}\cdot(\mathbf S_i\times\mathbf S_j)\\
&+K\sum_{\langle ij\rangle_1}\big(S^\gamma_iS^\gamma_j-\tfrac13\mathbf S_i\cdot\mathbf S_j\big)
-\Delta\sum_i(\hat{\mathbf n}\cdot\mathbf S_i)^2,
\end{aligned}
\label{eq:spin}
\end{equation}
where $J_{\perp,s}$ is the transverse Heisenberg coupling on the bonds $\langle ij\rangle_s$ of the $s$th shell and $K$ is the Kitaev coupling~\cite{Maksimov_2020} of the spin components $S^\gamma$ along the axis $\gamma$ of an ideal octahedron normal to the plane of a bond and its two bridging I atoms; $\Delta$ is a uniaxial anisotropy about the layer normal $\hat{\mathbf n}$.
The Kitaev term does not contribute to the hopping amplitudes~\cite{suppl}, which therefore determine the Heisenberg couplings directly: ferromagnetic on the first two shells, $J_{\perp,1}=-2.23$ and $J_{\perp,2}=-0.74$~meV, and antiferromagnetic on the third, $J_{\perp,3}=+0.33$~meV.
The imaginary part of the second-neighbor hopping yields the Dzyaloshinskii--Moriya coupling, $D_z=0.110$~meV, on the shortest bonds without an inversion center~\cite{Moriya_1960}.
The pairing amplitude of the first-neighbor bonds determines a combination of the Kitaev coupling with the off-diagonal couplings of Kitaev models; if we neglect the latter, it yields $K=1.14$~meV~\cite{suppl}.
Equation~(\ref{eq:spin}) assigns $J_\perp$ also to the spin components along the moments; consequently, the uniaxial term, $\Delta=\omega_0/2S=0.38$~meV in linear spin-wave theory, accounts for the anisotropy gap~\cite{suppl}.
The spin waves of Eq.~(\ref{eq:spin}) reproduce the computed magnon bands to within $0.9$~meV, and to within $0.10$~meV with the Heisenberg couplings of three further shells [Fig.~\ref{fig:model}(c)].
Since the hopping block alone, free of the Kitaev coupling, opens the gap of the Dirac magnons, the gap originates from the Dzyaloshinskii--Moriya coupling, although the Kitaev coupling is an order of magnitude larger.

\textit{Altermagnetic MnTe}---In $\alpha$-MnTe, the moments lie in the hexagonal plane and alternate between successive Mn planes~\cite{Kriegner_2017}.
A sixfold screw rotation or a mirror maps the planes of opposite moments onto each other, but neither a translation nor the inversion does~\cite{Liu_2024}.
Consequently, the electron bands split by spin~\cite{Smejkal_2022,Krempasky_2024,suppl} and the magnons by chirality~\cite{Smejkal_2023,Liu_2024} [Fig.~\ref{fig:mnte}(a)].
We describe MnTe in the local-density approximation with spin--orbit coupling and a Hubbard repulsion of $4$~eV on the Mn $3d$ shells, in the measured cell~\cite{suppl}.
The ground state is an insulator with a band gap of $0.53$~eV and moments of $4.48$~$\mu_{\mathrm B}$ in spheres around the Mn atoms~\cite{suppl}.
At $\Gamma$, the easy-plane anisotropy lifts the out-of-plane magnon to $1.38$~meV, whereas the in-plane one remains gapless~\cite{suppl}.
The magnon energies extend to $29.3$~meV, and their chiral splitting reaches $1.77$~meV along $\Gamma$--L and, because of spin--orbit coupling~\cite{suppl}, $1.80$~meV along $\Gamma$--L$'$, with the chiralities interchanged.
The magnon Wannier functions are centered on the Mn atoms [Fig.~\ref{fig:mnte}(b)], and their integrated spin corresponds to a length of $2.48$, close to the $S=5/2$ of the Mn$^{2+}$ ions; the spread of their pair centers is $1.06$~\AA$^2$~\cite{suppl}.

With $S=5/2$, the amplitudes yield the Heisenberg couplings $J_{ij}$ of Fig.~\ref{fig:mnte}(c)~\cite{suppl}, and four shells of them combine into the spin Hamiltonian
\begin{equation}
E=\sum_{s=1,2,3,a}J_s\sum_{\langle ij\rangle_s}\mathbf S_i\cdot\mathbf S_j+\Delta\sum_i(\hat{\mathbf c}\cdot\mathbf S_i)^2,
\label{eq:mnte}
\end{equation}
where $J_1$, $J_2$, and $J_3$ are the Heisenberg couplings of the first three shells, $J_a$ is that of the bonds $\langle ij\rangle_a$, $9.82$~\AA\ long, with the bond vectors $\pm(\mathbf d_l+\eta_i\mathbf c)$ for an atom $i$ of the sublattice $\eta_i=\pm1$, and $\Delta$ is an easy-plane anisotropy.
The lattice vector $\mathbf c$ and the unit vector $\hat{\mathbf c}$ point along the hexagonal axis, and the three vectors $\mathbf d_l$ are $\mathbf d_1=\mathbf a_1+2\mathbf a_2$ and its threefold images, with the in-plane lattice vectors $\mathbf a_1$ and $\mathbf a_2$~\cite{suppl}.
The couplings $J_1=3.05$ and $J_3=0.380$~meV connect the two sublattices and thus enter the pairing block, whereas $J_2=-0.157$~meV acts within a plane; $\Delta=7.2$~$\mu$eV follows from the gap at $\Gamma$.
A fit to neutron scattering with the same $S$ yields $J_1=3.99$, $J_2=-0.120$, and $J_3=0.472$~meV~\cite{Liu_2024}.
The chiral splitting, however, requires couplings that differ between the two sublattices.
The bonds of $9.82$~\AA\ provide them: along the same direction, the coupling is $J_a=73$~$\mu$eV in one sublattice and $J_b$, below $1$~$\mu$eV in magnitude, in the other.
The neutron fit assigns $68$ and $-22$~$\mu$eV to the two couplings~\cite{Liu_2024}, and energy mapping also indicates a dependence on the bond direction~\cite{Alaei_2025}.
Without $\Delta$, the spin waves of Eq.~(\ref{eq:mnte}) split by the difference of the diagonal elements of the hopping block,
\begin{equation}
  A_{11}(\mathbf q)-A_{22}(\mathbf q)=-4SJ_a\sin(\mathbf q\cdot\mathbf c)\sum_{l=1}^{3}\sin(\mathbf q\cdot\mathbf d_l),
  \label{eq:split}
\end{equation}
which vanishes on the nodal planes of the $g$-wave spin splitting~\cite{Smejkal_2022}; the neglected $J_b$ would enter as $J_a-J_b$.
Over the Brillouin zone, the splitting reaches $6\sqrt3\,SJ_a=1.9$~meV, although $J_a$ is about forty times smaller than $J_1$, since the contributions of all bonds of the shell add up.
The spin waves of Eq.~(\ref{eq:mnte}) reproduce the computed splitting to within $0.10$~meV and the magnon energies to within $1.03$~meV, or $0.02$~meV with the couplings of every bond; without $J_a$, the splitting nearly vanishes~\cite{suppl}.
The measured splitting along $\Gamma$--L reaches $2$~meV~\cite{Liu_2024}; the Supplemental Material compares the magnon energies of both materials with experiment~\cite{suppl}.

\textit{Conclusions}---Maximally localized magnon Wannier functions fix the gauge of the magnons and thus transform the transverse fluctuations of a first-principles ground state into a bosonic Hamiltonian in real space.
The Hamiltonian reproduces the magnon energies, and its hopping and pairing amplitudes determine the exchange tensor transverse to the moments.
In CrI$_3$, it assigns the computed gap of the Dirac magnons to the Dzyaloshinskii--Moriya coupling.
In MnTe, it traces the chiral splitting to long-range couplings whose dependence on the bond direction is opposite in the two sublattices.
Our construction extends to dynamical exchange--correlation kernels~\cite{Qian_2002,Gulevich_2023} and, with the density matrix in place of the densities, to the screened interaction of the Bethe--Salpeter equation~\cite{Olsen_2021,Esquembre_2025}.
With suitable trial functions, it could also localize other low-energy collective excitations, such as the spin--orbit excitons of correlated insulators~\cite{Warzanowski_2020}.

\begin{acknowledgments}
We thank Stepan Tsirkin and Iurii Timrov for fruitful discussions.
Y.Z., E.C.-A., and O.V.Y. acknowledge Swiss National Science Foundation Grants No.~224624 and 238150.
Calculations used Swiss National Supercomputing Centre resources under Project No.~lp186.
D.K. acknowledges Taiwan National Science and Technology Council Grant No.~114-2112-M-006-034-MY3, Slovak Academy of Sciences Project IMPULZ-2021-26 SUPERSPIN, and Slovak Research and Development Agency Contract No.~APVV-24-0134.

Yaroslav Zhumagulov wrote the response code, its tests, the calculation workflows, and the analysis and plotting scripts with the AI coding assistant Claude Code (Anthropic), using the Claude Opus (versions 4.8, 5, 5.5, and 5.6) and Claude Fable (versions 5, 5.1, and 5.2) models, which also searched the literature, checked citations against their sources, and drafted and revised parts of the text.
Yaroslav Zhumagulov directed each step, chose the identities that validate the code, checked the derivations, numerical results, figures, and cited statements, and takes full responsibility for them.
\end{acknowledgments}

\textit{Data availability}---We generated the data supporting our findings by numerical calculations and will make the inputs and scripts of all calculations publicly available upon publication.

\nocite{Giannozzi_2009,Giannozzi_2017,Perdew_1992,Barth_1972,Hamann_2013,van_Setten_2018,Lehtola_2018,Lowdin_1950,Pizzi_2020,Ismail_Beigi_2006,Sohier_2017,Xiao_2010,Zhang_2026,Dudarev_1998,Timrov_2020,Gronvold_1972}

\bibliography{refs}

\end{document}